\documentclass[reprint, prl, superscriptaddress, floatfix, noeprint]{revtex4-2}

\usepackage{hyperref}
\hypersetup{colorlinks=true, linkcolor=blue, citecolor=blue, urlcolor=blue}
\usepackage{graphicx}
\usepackage{amsmath}
\usepackage{svg}
\usepackage[symbol*]{footmisc}
\usepackage{siunitx}
\usepackage{mathptmx}
\usepackage{xcolor}
\usepackage{comment}
\usepackage{siunitx} 
\setcitestyle{super}

\makeatletter
\newcommand*{\balancecolsandclearpage}{%
  \close@column@grid
  \clearpage
  \twocolumngrid
}
\makeatother

\DefineFNsymbolsTM{otherfnsymbols}{
  \textdagger    \dagger
  \textdaggerdbl \ddagger
  \textsection   \mathsection
  \textparagraph \mathparagraph
 }
\setfnsymbol{otherfnsymbols}

\newcommand{\beq}{\begin{equation}}
\newcommand{\eeq}{\end{equation}}
\newcommand{\bal}{\begin{align}}
\newcommand{\eal}{\end{align}}

\begin{document}

\title{Electric and magnetic control of proximity coupling in WSe\textsubscript{2}/CrI\textsubscript{3} heterostructures
}

\author{Felix Hellenkamp}
\author{Yiheng Li}
\author{Lutz Waldecker}
\affiliation{2nd Institute of Physics and JARA-FIT, RWTH Aachen University, 52074 Aachen, Germany}
\author{Wendong Wang}
\affiliation{National Graphene Institute, University of Manchester, Manchester M13 9PL, United Kingdom}
\affiliation{Department of Physics and Astronomy, University of Manchester, Manchester M13 9PL, United Kingdom}
\author{Natalie Kuhn}
\affiliation{2nd Institute of Physics and JARA-FIT, RWTH Aachen University, 52074 Aachen, Germany}
\author{Kenji Watanabe}
\affiliation{Research Center for Electronic and Optical Materials, National Institute for Materials Science, 1-1 Namiki, Tsukuba 305-0044, Japan}
\author{Takashi Taniguchi}
\affiliation{Research Center for Materials Nanoarchitectonics, National Institute for Materials Science, 1-1 Namiki, Tsukuba 305-0044, Japan}
\author{Roman Gorbachev}
\affiliation{National Graphene Institute, University of Manchester, Manchester M13 9PL, United Kingdom}
\affiliation{Department of Physics and Astronomy, University of Manchester, Manchester M13 9PL, United Kingdom}
\author{Christoph Stampfer}
\affiliation{2nd Institute of Physics and JARA-FIT, RWTH Aachen University, 52074 Aachen, Germany}
\affiliation{Peter Gr\"unberg Institute (PGI-9), Forschungszentrum J\"ulich, 52425 J\"ulich, Germany}
\author{Bernd Beschoten}
\email{bernd.beschoten@physik.rwth-aachen.de}
\affiliation{2nd Institute of Physics and JARA-FIT, RWTH Aachen University, 52074 Aachen, Germany}

\begin{abstract}

Magnetic proximity coupling offers a powerful route for tailoring the electronic and optical properties of two-dimensional semiconductors, yet strategies for controlling the underlying interlayer hybridization remain largely unexplored. Here, we show that the electric displacement field and internal magnetic order control valley-dependent and valley-independent exciton energy shifts in dual-gated monolayer WSe\textsubscript{2}/trilayer CrI\textsubscript{3} heterostructures. Using helicity-resolved reflection-contrast spectroscopy and magnetic circular dichroism, we find that an out-of-plane electric displacement field enhances the neutral-exciton valley splitting by $50$\%, from $2$ to $3\,$meV, without changing the magnetic configuration of the CrI\textsubscript{3}.  Remarkably, magnetization reversal of the middle CrI\textsubscript{3}  layer induces an electrically tunable, valley-independent exciton energy shift of up to $1.6\,$meV while the interfacial magnetization remains unchanged. The displacement-field-dependent exciton energies and valley-selective hole-filling signatures provide evidence for enhanced spin-selective valence-band hybridization, while a higher energy resonance attributed to a charge-transfer exciton resonance suggests increasing conduction-band hybridization at larger displacement fields. Comparing antiferromagnetic and ferromagnetic interlayer alignment, we find that the pronounced valence band hybridization develops at smaller displacement fields in the ferromagnetic configuration, suggesting that the internal magnetic order modifies the interlayer hybridization between WSe\textsubscript{2} and CrI\textsubscript{3}.  Our findings identify the electric displacement field and the internal magnetic order as distinct control parameters for magnetic proximity effects in van der Waals heterostructures.

\end{abstract}
\maketitle
\section{Introduction}
\begin{figure*}[t]
    \centering
    \includegraphics[width=1\linewidth]{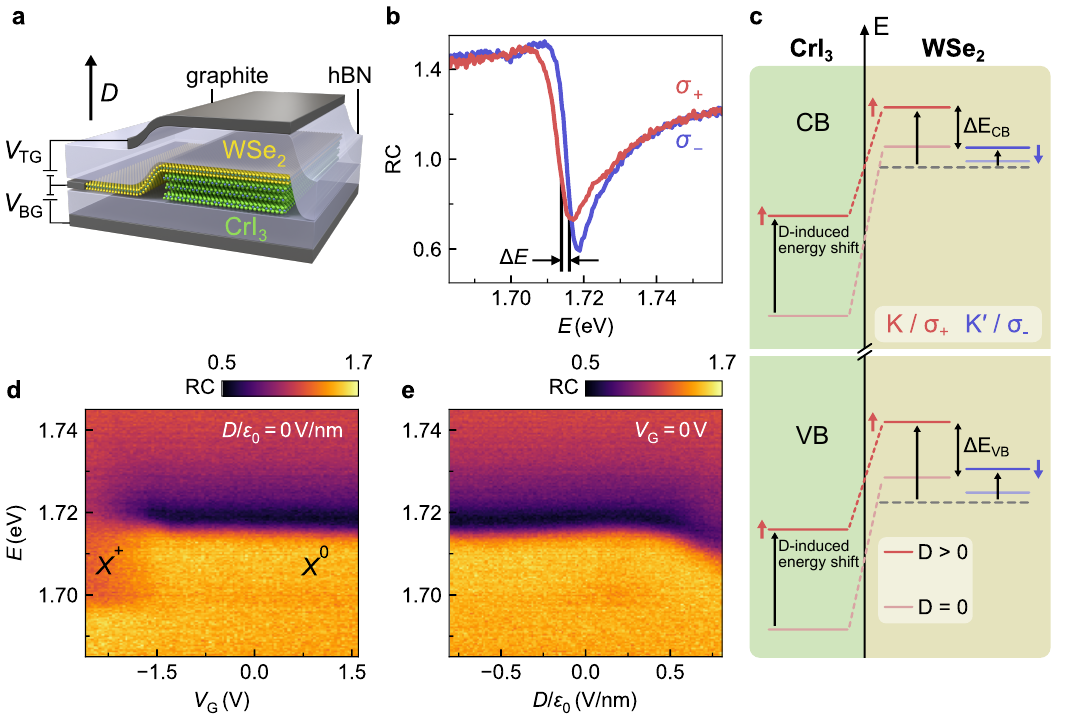}
    \caption{\textbf{Device and displacement field dependence of the WSe\textsubscript{2}/CrI\textsubscript{3} optical response.} \textbf{a}~Schematic illustration of the dual-gated monolayer WSe\textsubscript{2}/trilayer CrI\textsubscript{3} heterostructure encapsulated in hBN. \textbf{b}~RC spectra at $V_\mathrm{G} = 0\,$V and $D/\epsilon_0 = 0\,$V/nm for $\sigma_+$ (red) and $\sigma_-$ (blue) excitation. The neutral exciton $X^0$ resonance exhibits a proximity-induced valley splitting of approximately $2\,$meV with lower resonance energy and smaller amplitude for $\sigma_+$ excitation. 
   \textbf{c}~Schematic spin-dependent band alignment of CrI\textsubscript{3} and WSe\textsubscript{2} at zero (light colors) and positive (dark colors) displacement fields. The spin-polarized CrI\textsubscript{3} conduction and valence bands lie below the corresponding WSe\textsubscript{2} states. A positive $D$-field shifts the CrI\textsubscript{3} states towards higher energies, reducing their separation from the WSe\textsubscript{2} states and enhancing spin-selective interlayer hybridization. The resulting level repulsion shifts the WSe\textsubscript{2} bands upwards in both valleys with different magnitudes for the K and K$'$ valleys. The corresponding conduction- and valence-band valley splittings are denoted $\Delta E_\mathrm{CB}$ and $\Delta E_\mathrm{VB}$, respectively. Gray dashed lines indicate the WSe\textsubscript{2}  band edges without proximity-induced hybridization. The valence band (VB) and conduction band (CB) contributions affect the optical transition energies with opposite signs.  
    \textbf{d}~RC as a function of $V_\mathrm{G}$ at $D/\epsilon_0 = 0\,$V/nm for $\sigma_+$ excitation. At negative $V_\mathrm{G}$, hole doping of the WSe\textsubscript{2} VB leads to the emergence of positively charged excitons ($X^+$). \textbf{e}~RC as a function of $D/\epsilon_0$ at $V_\mathrm{G} = 0\,$V for $\sigma_+$ excitation, showing a pronounced redshift and a reduction in amplitude of the $X^0$ resonance for positive $D$. %
    }
    \label{fig:1}
\end{figure*}
Monolayer transition metal dichalcogenides (TMDs) such as tungsten diselenide (WSe\textsubscript{2}) host two inequivalent valleys at the K and K$'$ points of the Brillouin zone. Broken inversion symmetry and strong spin-orbit coupling give rise to spin-split band edges, while time-reversal symmetry relates states with opposite spin polarizations in the two valleys, resulting in spin-valley locking. Valley-contrasting optical selection rules allow excitons in the two valleys to be addressed selectively with circularly polarized light~\cite{wang2018colloquium,jones2013optical,Volmer2017Jun,mak2018light,yao2008valley,wu2018valley,Ersfeld2019Jun,Ersfeld2020May,Volmer2023Aug}. Owing to reduced dielectric screening in two dimensions, these excitons are strongly bound and dominate the optical response near the band edge~\cite{mak2016photonics,wang2018colloquium,Tebbe2023Apr}. The optically accessible valley degree of freedom is a promising information carrier for valleytronic applications~\cite{vitale2018valleytronics,schaibley2016valleytronics}. Exploiting this degree of freedom requires control over the energy splitting between the two valleys. In WSe\textsubscript{2}, an external magnetic field induces a relatively small exciton valley splitting of only $0.23\,$meV/T~\cite{srivastava2015valley}, making magnetic proximity coupling to 2D magnets an attractive alternative~\cite{zhao2017enhanced}.  

Among 2D magnets, chromium triiodide (CrI\textsubscript{3}) is particularly promising for inducing a valley splitting in adjacent TMD monolayers. Its individual layers are ferromagnetically ordered with an out-of-plane easy axis, while adjacent layers in few-layer CrI\textsubscript{3} couple antiferromagnetically~\cite{Li2019Dec}. In WSe\textsubscript{2}/CrI\textsubscript{3} heterostructures, magnetic proximity coupling induces an exciton valley splitting $\Delta E$ with a magnitude of approximately $2\,$meV, equivalent to an external magnetic field of about $10\,$T~\cite{zhong2017van,seyler2018valley,Kuhn2026Nov}. The sign of this splitting is primarily determined by the magnetization direction of the interfacial CrI\textsubscript{3} layer and can be reversed by switching its magnetization direction~\cite{zhong2017van,Kuhn2026Nov}. Previous work has demonstrated that magnetic proximity effects in WSe\textsubscript{2}/CrI\textsubscript{3} can depend on the magnetic configuration beyond the adjacent interface~\cite{Kuhn2026Nov,zhong2020layer}. 
While magnetic proximity effects in TMDs are commonly described in terms of an effective exchange field that lifts the valley degeneracy, this picture does not fully capture the consequences of interlayer electronic coupling. In particular, Choi \textit{et al.} showed that magnetic proximity coupling in MoSe\textsubscript{2}/CrBr\textsubscript{3} heterostructures can induce asymmetric energy shifts in the two valleys in contrast to the symmetric valley Zeeman shift induced by an external magnetic field~\cite{Choi2023Mar}. These findings raise the question of how the electronic structures and internal magnetic configuration of a layered magnet affect the excitonic properties of an adjacent semiconductor. Optical excitation has been used to modulate magnetic proximity effects~\cite{seyler2018valley}, while electrostatic gating allows control of the magnetic state of CrI\textsubscript{3}~\cite{jiang2018controlling,Huang2018electrical, Jiang2018May,li2020electrical}. 
Theoretical studies predict substantial electrical tunability of the valley splitting in WSe\textsubscript{2}/CrI\textsubscript{3} and related TMD/magnet heterostructures, with additional control by the relative twist angle and stacking configuration~\cite{Zollner2019Aug,zollner2023strong,xie2018electric,wang2022tunable,Ge2022Feb}. 
Experimentally, Ciorciaro \textit{et al.} demonstrated an electrically induced variation of the exciton valley splitting by approximately $15\,$\% in MoSe\textsubscript{2}/CrBr\textsubscript{3}~\cite{ciorciaro2020observation}. However, the electrical tunability of the valley splitting in WSe\textsubscript{2}/CrI\textsubscript{3} and the relative roles of valence band and conduction band hybridization remain to be established.

Here, we investigate how electric fields and the internal magnetic order of CrI\textsubscript{3} affect the magnetic proximity coupling in dual-gated monolayer WSe\textsubscript{2}/trilayer CrI\textsubscript{3} heterostructures  (schematic in Figure~\ref{fig:1}a). Combining helicity-resolved reflection-contrast (RC) spectroscopy with magnetic circular dichroism (MCD), we distinguish electric-field-induced changes in the exciton valley splitting from energy shifts associated with the magnetization reversal of the middle CrI\textsubscript{3} layer at constant interfacial magnetization. We further compare antiferromagnetic and ferromagnetic configurations to examine how the internal magnetic order affects the displacement-field dependence of the exciton resonance energies.

Microscopically, magnetic proximity coupling can be understood in terms of interlayer hybridization, i.e. the mixing of electronic states in WSe\textsubscript{2} with the spin-polarized states in the adjacent  CrI\textsubscript{3} layer~\cite{zhong2017van,seyler2018valley,Zollner2019Aug,zhong2020layer,zollner2023strong,xie2018electric,beer2024proximity}. 
Spin-valley locking in WSe\textsubscript{2} leads to valley-dependent hybridization and, consequently, different band-edge shifts in the two valleys. Figure~\ref{fig:1}c schematically illustrates the corresponding band alignment at zero and positive displacement fields, indicated by light and dark colors, respectively. Since the relevant CrI\textsubscript{3} conduction band (CB) and valence band (VB) states lie below their WSe\textsubscript{2} counterparts, interlayer hybridization shifts the WSe\textsubscript{2} band edges to higher energies through level repulsion. The magnitude of these energy shifts depends on the interlayer coupling matrix elements and the energy separation between the interacting states. 
A positive displacement field shifts the CrI\textsubscript{3} states upward in energy relative to those of WSe\textsubscript{2}, reducing their energy separation and thereby enhancing  hybridization. 
The spin-selectivity of the interlayer coupling, together with the different orbital characters and energetic alignments of the CB and VB states, can lead to distinct displacement-field dependences of their respective valley splittings, $\Delta E_\mathrm{CB}$ and $\Delta E_\mathrm{VB}$. Importantly, the VB and CB energy shifts contribute with opposite signs to the optical transition energies. An upward shift of the VB edge reduces the transition energy, whereas an upward shift of the CB edge increases it. 
The resulting exciton valley splitting thus depends on the competing VB and CB contributions as well as on possible differences in exciton binding energies between the two valleys.

\section{Results}
The investigated devices consist of a monolayer WSe\textsubscript{2} proximity-coupled to trilayer CrI\textsubscript{3} and encapsulated in hexagonal boron nitride (hBN), as schematically shown in Figure~\ref{fig:1}a. The dual-gate geometry allows us to independently vary the effective gate voltage $V_\mathrm{G}$ and the out-of-plane displacement field $D$ by applying gate voltages $V_\mathrm{TG}$ and $V_\mathrm{BG}$ to the top and bottom graphite gates, respectively (see Methods).
Figure~\ref{fig:1}b shows helicity-resolved reflection contrast  spectra recorded at $T = 4.2\,$K, $V_\mathrm{G} = 0\,$V and $D/\epsilon_0 = 0\,$V/nm. Prior to the measurements at $B = 0\,$T, the sample was magnetized at $B=+2\,$T. Both spectra exhibit the neutral exciton ($X^0$) resonance, which occurs at around $1.714$ and $1.716\,$eV for $\sigma_+$ and $\sigma_-$ excitation, respectively, resulting in a proximity-induced valley splitting $\Delta E=E_0^+ -E_0^-$ of approximately $-2\,$meV. The lower resonance energy for $\sigma_+$ excitation is consistent with the schematic band structure in Fig.~\ref{fig:1}c, where the hybridization-induced VB shift exceeds the opposing contribution from the CB. In addition to this energy difference, the $X^0$ resonance shows a smaller amplitude for $\sigma_+$ than for $\sigma_-$ excitation. 

Figure~\ref{fig:1}d shows the dependence of the RC spectra on the effective gate voltage $V_\mathrm{G}$ at $D/\epsilon_0 = 0\,$V/nm for $\sigma_+$ excitation. For positive $V_\mathrm{G}$, the $X^0$ resonance remains largely unchanged, consistent with the type-II band alignment of the heterostructure, which favors electron population in CrI\textsubscript{3} rather than in the WSe\textsubscript{2} CB~\cite{zhong2017van,zhang2019valley}.
At sufficiently negative $V_\mathrm{G}$ there is hole doping of WSe\textsubscript{2}, seen by the appearance of a positively charged exciton resonance ($X^+$) at lower energies and a reduction of the $X^0$ resonance amplitude~\cite {ross2013electrical,Sidler2017}. 
Figure ~\ref{fig:1}e shows the corresponding dependence on $D$ at $V_\mathrm{G}=0\,$V. While the $X^0$ resonance energy remains nearly unchanged for negative $D$, a pronounced redshift develops above $D/\epsilon_0 \approx 0.5\,$V/nm. This redshift is accompanied by a broadening and a reduction in amplitude of the $X^0$ resonance. The corresponding band alignment at $D>0$ is illustrated in Fig.~\ref{fig:1}c, showing how the reduced energy separation between CrI\textsubscript{3} and WSe\textsubscript{2} bands can enhance their spin-selective hybridization. The relative contributions of VB and CB hybridization to the optical response are examined in detail below.
Qualitatively similar behavior is observed for  $\sigma_-$ excitation (see Supporting Information).

\begin{figure*}[t]
    \centering
    \includegraphics[width=\linewidth]{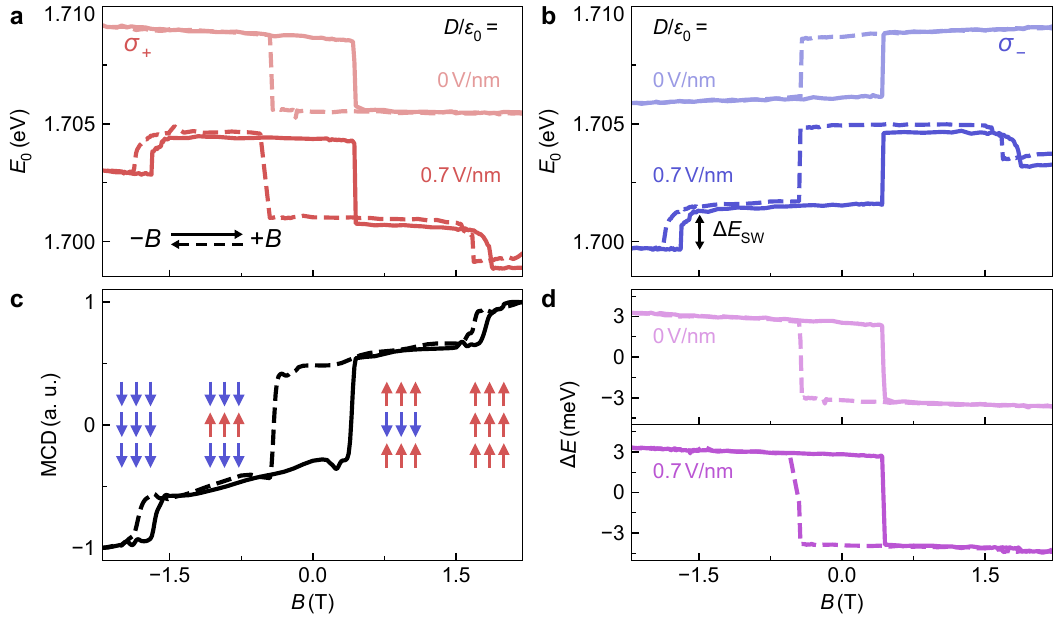}
    \caption{\textbf{Exciton response to the magnetic configuration of trilayer CrI\textsubscript{3}.} \textbf{a,b} Neutral-exciton resonance energy $E_0$ as a function of the out-of-plane magnetic field $B$ under \textbf{a} $\sigma_+$ and \textbf{b} $\sigma_-$ excitation, measured at $D/\epsilon_0 = 0\,$V/nm (light colors) and $0.7\,$V/nm (dark colors). Solid (dashed) lines denote trace (retrace) as indicated by the arrows in a. At $D/\epsilon_0=0\,$V/nm, a hysteretic switch at $|B| \approx 0.4\,$T arises from the reversal of the interface CrI\textsubscript{3} layer. At $0.7\,$V/nm, an additional hysteretic switch appears at $|B| \approx 1.8\,$T. \textbf{c} Magnetic circular dichroism (MCD) of CrI\textsubscript{3} as a function of $B$. The arrows illustrate the magnetic configurations of the three CrI\textsubscript{3} layers inferred from the switching sequence. \textbf{d} Magnetic-field-dependent exciton valley splitting $\Delta E = E_0^{+} - E_0^{-}$ at $0\,$V/nm (upper panel) and $0.7\,$V/nm (lower panel). The inner transition reverses the sign of the valley splitting, while the nearly helicity-independent switching-induced energy shift cancels in $\Delta E$. The magnitude of the valley splitting is enhanced at positive displacement field.}
    \label{fig:2}
\end{figure*}

\subsection{Sensing of the middle CrI\textsubscript{3} layer}
To investigate how the magnetic configuration of CrI\textsubscript{3} affects the optical response WSe\textsubscript{2}, we extract the neutral exciton resonance energy $E_0$ as a function of the out-of-plane magnetic field $B$ for both light helicities, see Figs.~\ref{fig:2}a and  \ref{fig:2}b. At $D/\epsilon_0 = 0\,$V/nm, the resonance energies exhibit a hysteretic switch at $B \approx \pm 0.4\,$T. At $D/\epsilon_0 = 0.7\,$V/nm, both resonances are redshifted, and an additional hysteretic transition appears at $B \approx \pm 1.8\,$T, producing an exciton energy shift of approximately $1.6\,$meV for both helicities. To identify the corresponding magnetic configurations, we compare these transitions with MCD measurements, which probe the total magnetization of the trilayer CrI\textsubscript{3} (see Fig.~\ref{fig:2}c). The MCD exhibits transitions at corresponding magnetic fields, consistent with the expected switching sequence of antiferromagnetically coupled CrI\textsubscript{3} layers~\cite{huang2017layer,Kuhn2026Nov} (see Supporting Information for details on MCD data acquisition). As illustrated by the arrows in Fig.~\ref{fig:2}c, the outer transitions occur between a layered antiferromagnetic configuration and a fully ferromagnetically aligned state. They involve the reversal of the middle CrI\textsubscript{3} layer while the magnetization of the interfacial layer remains unchanged. In contrast, the inner transitions in the MCD curve connect the two oppositely oriented antiferromagnetic configurations and thus also reverse the magnetization of the interfacial layer.

Comparison of Figs.~\ref{fig:2}a and \ref{fig:2}b reveals distinctly different helicity dependencies of the switches at small and large magnetic fields. At the inner transition, the exciton resonance energy shifts in opposite directions for $\sigma_+$ and $\sigma_-$ excitation, resulting in a sign reversal of the valley splitting $\Delta E$ as seen in Fig.~\ref{fig:2}d. In contrast, the switching-induced exciton energy shift at the outer transition has a similar magnitude and sign for both helicities, with both resonance energies decreasing upon ferromagnetic alignment of the CrI\textsubscript{3} layers. As a result, their energy shifts cancel in the valley splitting. This reveals a valley-independent proximity effect that depends on the relative alignment of the CrI\textsubscript{3} layers rather than solely on the magnetization of the interfacial layer.
Figure~\ref{fig:2}d also shows an enhanced magnitude of the valley splitting at $D/\epsilon_0 = 0.7\,$V/nm. The valley-independent shift associated with the reversal of the middle layer demonstrates that the optical response of the WSe\textsubscript{2} is sensitive to changes in the magnetic configuration beyond the interfacial CrI\textsubscript{3} layer. 
\begin{figure*}[t]
    \centering
    \includegraphics[width=\linewidth]{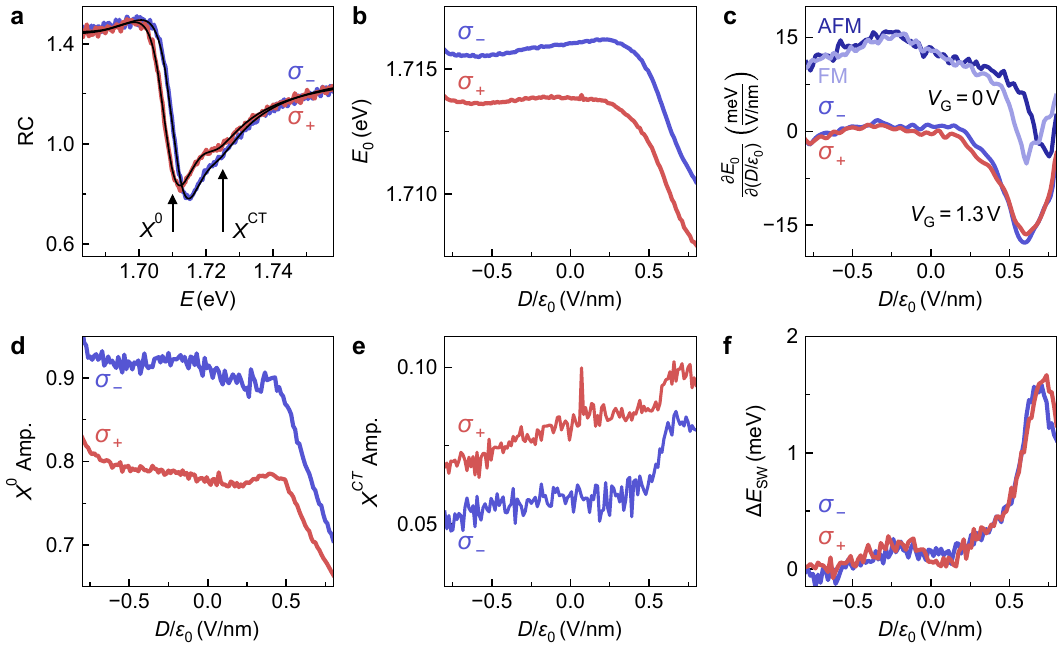}
    \caption{\textbf{Displacement field dependence of interlayer hybridization.} \textbf{a}~RC spectra at $D/\epsilon_0 = 0.8\,$V/nm and $V_\mathrm{G}=1.3\,$V for $\sigma_+$ (red) and $\sigma_-$ (blue) excitation. Black lines are spectral fits. The arrows mark the neutral exciton $X^0$ and the charge-transfer exciton $X^\mathrm{CT}$. \textbf{b}~Neutral exciton resonance energy $E_0$ as a function of $D/\epsilon_0$ for both helicities. \textbf{c}~Corresponding displacement-field derivative $\partial E_0/\partial(D/\epsilon_0)$ for AFM alignment at $1.3\,$V (lower curves). The upper curves compare the derivatives for AFM (dark blue) at $B=1.6\,$T  and FM (light blue) alignment at $B=1.8\,$T of the CrI$_3$ layers for $\sigma_-$ excitation at $V_\mathrm{G}=0\,$V (curves are vertically offset for clarity). The pronounced minimum in the derivatives occurs at smaller $D$-fields for FM than for AFM alignment. \textbf{d,e}~Fitted amplitudes of the $X^0$ (\textbf{d}) and $X^\mathrm{CT}$ (\textbf{e}) resonances in units of RC vs $D$. The decrease in $X^0$ and increase in $X^\mathrm{CT}$ at positive $D$ are consistent with increasing interlayer hybridization and a redistribution of optical spectral weight. \textbf{f}~Switching-induced exciton energy shift  $\Delta E_\mathrm{SW} = E_\mathrm{0,AFM} - E_\mathrm{0,FM}$ in $E_0$ measured at $V_\mathrm{G}=0$~V, associated with magnetization reversal of the middle CrI\textsubscript{3} layer, as a function of $D/\epsilon_0$ for both helicities.}
    \label{fig:3}
\end{figure*}

\subsection{Electrical and magnetic control of interlayer hybridization}
Figure~\ref{fig:3} provides a detailed analysis of the $D$-field dependence of the excitonic response and its sensitivity to the magnetic configuration of CrI\textsubscript{3}. Figures~\ref{fig:3}a--e present data acquired at $V_\mathrm{G}=1.3\,$V, except for the comparison of the AFM and FM configurations in Fig.~\ref{fig:3}c (upper curve), for which $V_\mathrm{G} = 0\,$V. Figure~\ref{fig:3}a shows helicity-resolved RC spectra at $D/\epsilon_0=0.8\,$V/nm. At this $D$ field the neutral exciton $X^0$ resonance is redshifted and exhibits a reduced amplitude for both helicities. In addition, a weaker resonance emerges at higher energy around $1.725\,$eV. The evolution of the $X^0$ resonance energy $E_0$ is shown in Fig.~\ref{fig:3}b (see Supporting Information for the fitting procedure). While $E_0$ varies only weakly for negative $D$, it decreases by several meV for positive $D$. This behavior becomes particularly apparent in the derivative $\partial E_0/\partial(D/\epsilon_0)$ shown in Fig.~\ref{fig:3}c (lower curves). For both helicities, the derivative becomes increasingly negative at positive $D$, before partially recovering towards zero above approximately $0.6\,$V/nm.

The pronounced redshift is consistent with an enhanced hybridization between the WSe\textsubscript{2} and CrI\textsubscript{3} valence bands. For positive displacement fields, the relevant CrI\textsubscript{3} valence band states move closer in energy to those of WSe\textsubscript{2}, increasing their admixture. The resulting stronger level repulsion shifts the WSe\textsubscript{2} VB states upwards, thereby reducing the optical transition energy as illustrated in Fig.~\ref{fig:1}c~\cite{zollner2023strong,xie2018electric}. 
The redshift observed for both helicities indicates that the electronic states in both valleys are affected. In contrast, an upward shift of the WSe\textsubscript{2} conduction-band edges would increase the optical transition energy and thus counteract the VB-induced redshift. The observed decrease in exciton resonance energy is consistent with a dominant VB contribution, assuming that displacement-field-induced changes in the exciton binding energy are comparatively small.

The higher energy resonance in Fig.~\ref{fig:3}a indicates that CB hybridization becomes increasingly relevant at positive displacement fields. We associate this feature with the charge-transfer exciton $X^{\mathrm{CT}}$ predicted theoretically for 
WSe\textsubscript{2}/CrI\textsubscript{3} by Hei{\ss}enb\"uttel \textit{et al.}~\cite{heissenbuttel2021valley}. Hybridization between WSe\textsubscript{2} and CrI\textsubscript{3} conduction band states yields an interlayer component in the electron wave function, allowing the electron to reside partially in CrI\textsubscript{3} while the hole remains in the WSe\textsubscript{2} VB. The resulting excitonic state can acquire optical activity through its WSe\textsubscript{2} character. As the relevant CrI\textsubscript{3} states are spin-polarized, this admixture is expected to differ between the two valleys. Indeed, at zero displacement field, the $X^{\mathrm{CT}}$ resonance is only weakly visible, predominantly for $\sigma_+$ excitation (Fig.~\ref{fig:1}b), whereas it becomes more pronounced for both helicities at large positive $D$ (Fig.~\ref{fig:3}a). Figures~\ref{fig:3}d and \ref{fig:3}e show the fitted amplitudes of the $X^{0}$ and $X^{\mathrm{CT}}$ resonances, respectively. With increasing positive $D$-field, the $X^{0}$ amplitude decreases while that of $X^{\mathrm{CT}}$ increases. For $\sigma_+$ excitation, the $X^{\mathrm{CT}}$ amplitude increases over the investigated range, whereas for $\sigma_-$ excitation the increase becomes more pronounced at larger positive displacement fields. These trends are consistent with a $ D$-field-induced increase in CB hybridization that differs between the two valleys, accompanied by a redistribution of optical spectral weight between the two excitonic resonances.

\begin{figure*}[t]
    \centering
    \includegraphics[width=\linewidth]{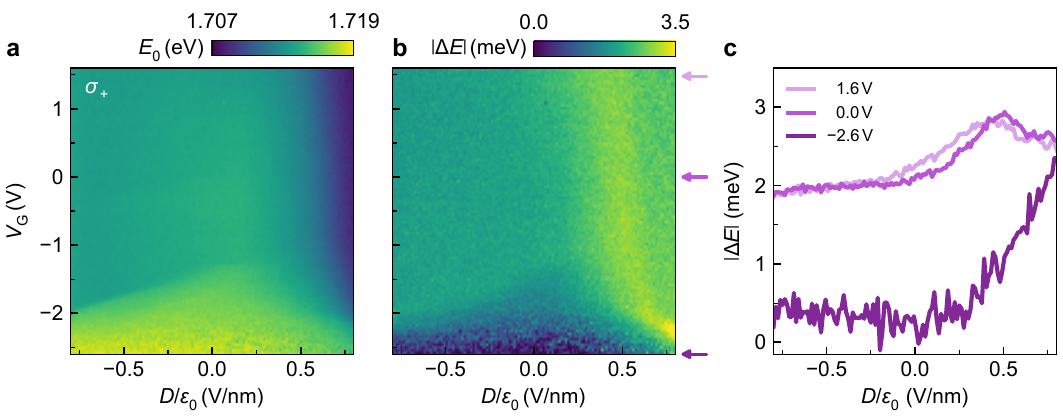}
    \caption{\textbf{Displacement field enhancement of the proximity-induced exciton valley splitting.} \textbf{a} $X^0$ resonance energy $E_0$ under $\sigma_+$ excitation as a function of $D/\epsilon_0$ and $V_\mathrm{G}$. The pronounced redshift at positive $D$ persists over a broad gate-voltage range, while hole doping at large negative $V_\mathrm{G}$ changes the exciton energy and its $D$-field dependence. \textbf{b} Exciton valley splitting $|\Delta E| = |E_0^+ - E_0^-|$ as a function of $D/\epsilon_0$ and $V_\mathrm{G}$. At positive $D$, the splitting is enhanced and strongly reduced in parts of the hole-doped regime. Arrows mark the gate voltages selected for the linecuts in c. \textbf{c} Linecuts of $|\Delta E|$ at $V_\mathrm{G} = 1.6$, $0$ and $-2.6\,$V. At $1.6$ and $0\,$V, $|\Delta E|$ increases by $50\,$\%, from $2$ to $3\,$meV, over $\sim 0.5\,$V/nm. At $-2.6\,$V, the splitting is strongly suppressed at negative $D$ and increases towards $\sim 2\,$meV at large positive $D$.} 
    \label{fig:4}
\end{figure*}

The increasing CB contribution may also account for the reduced rate of the $X^0$ redshift at the largest $D$ fields. As illustrated in Fig.~\ref{fig:1}c, the hybridization-induced upward shift of the  WSe\textsubscript{2} CB counteracts the VB-induced reduction of the band gap. The partial recovery of $\partial E_0/\partial(D/\epsilon_0)$ above approximately $0.6\,$V/nm (Fig.~\ref{fig:3}c) is consistent with this competing contribution, although a reduction in the rate of the VB-induced energy shift may also play a role. Together, the evolution of the neutral exciton energy and the emergence of the charge-transfer exciton resonance suggest a crossover from a regime in which VB hybridization predominantly determines the $D$-field dependence of the exciton energy to one where CB hybridization becomes increasingly relevant.

We now return to the switching-induced shift of the neutral exciton resonance energy associated with the reversal of the magnetization of the middle CrI\textsubscript{3} layer. Figure~\ref{fig:3}f shows the switching-induced energy shift, $\Delta E_\mathrm{SW}= E_\mathrm{0,AFM} - E_\mathrm{0,FM}$, as a function of $D$ for both helicities. The shift is nearly absent at negative $D$, reaches approximately $1.6\,$meV around $D/\varepsilon_0 = 0.7\,$V/nm, before decreasing at higher fields. This evolution broadly follows the $D$ dependence of the exciton redshift (Fig.~\ref{fig:3}c), suggesting a close connection between the switching-induced energy shift and interlayer hybridization.
Further insight is obtained from comparing the displacement-field derivatives of the exciton resonance energy for the AFM and FM configurations of the CrI\textsubscript{3} trilayer shown for $\sigma_-$ excitation in Fig.~\ref{fig:3}c (upper curves, see Supporting Information for $\sigma_+$ excitation). Upon ferromagnetic alignment of the CrI\textsubscript{3} layers, the pronounced redshift sets in at smaller $D$ and the minimum of the derivative shifts from $D/\varepsilon_0 \approx 0.75\,$V/nm in the AFM configuration to $\sim 0.6\,$V/nm in the FM configuration. The two derivatives cross at $D/\varepsilon_0 \approx 0.7\,$V/nm close to the maximum of $\Delta E_\mathrm{SW}$ in Fig.~\ref{fig:3}f. These observations show that reversal of the middle CrI\textsubscript{3} layer substantially modifies the displacement-field response of the WSe\textsubscript{2} exciton.
The earlier onset of the pronounced redshift in the FM configuration demonstrates that the displacement-field dependence of the WSe\textsubscript{2} exciton is sensitive to the internal magnetic order of CrI\textsubscript{3}. This behavior may originate from changes in the electronic structure of CrI\textsubscript{3} upon reversal of the magnetization of its middle layer. Previous theoretical and experimental studies have shown that the relative magnetic alignment of adjacent CrI\textsubscript{3} layers affects their interlayer hybridization and the spatial distribution of electronic states~\cite{Soriano2019Sep,Qiu2021Jan}. Such changes may modify the relative band alignment as well as interlayer  coupling matrix elements at the WSe\textsubscript{2}/CrI\textsubscript{3} interface, thereby shifting the displacement field at which the pronounced redshift develops. Moreover, the valley-independent energy shift accompanying magnetic switching cannot be explained solely by a conventional proximity-induced valley Zeeman effect. While changes in band alignment and hybridization provide a plausible explanation, the present data do not allow us to establish the microscopic origin of this shift.
Irrespective of the microscopic details, our results identify two distinct control parameters for the interlayer hybridization in WSe\textsubscript{2}/CrI\textsubscript{3} heterostructures: (1) the electric displacement field, which continuously tunes the relative band alignment, and (2) the magnetic configuration of the CrI\textsubscript{3} layers, which can be switched by an external magnetic field without reversing the interfacial magnetization.

\begin{figure*}[t]
    \centering
    \includegraphics[width=\linewidth]{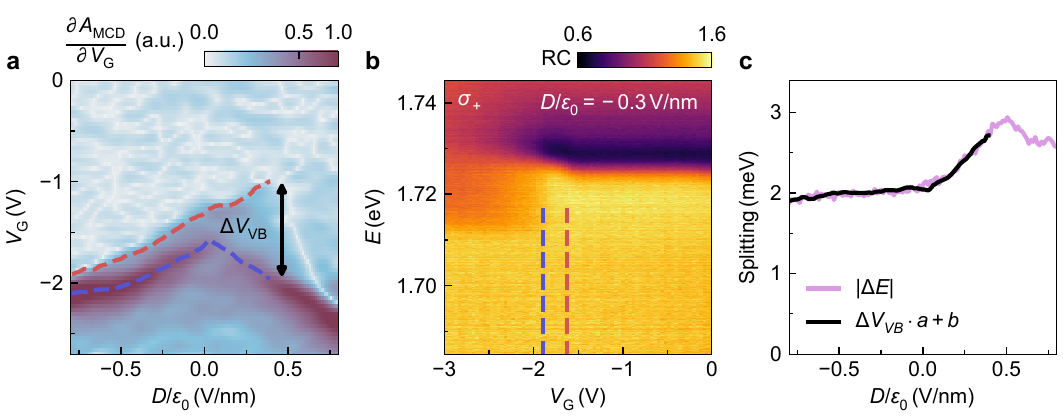}
    \caption{\textbf{Displacement field-dependent valence band splitting.} \textbf{a} Gate voltage derivative of the neutral exciton MCD amplitude $A_{\mathrm{MCD}}$, plotted as a function of $D/\epsilon_0$ and $V_\mathrm{G}$. The red and blue dashed lines indicate the first and the second hole-filling thresholds, associated with the onset of hole occupation in the upper and lower valley-resolved WSe\textsubscript{2} valence bands, respectively.
    Their gate-voltage separation $\Delta V_{\mathrm{VB}}$ (black arrow) reflects the valence band splitting and increases at positive $D$. \textbf{b} RC spectra under $\sigma_+$ excitation as a function of $V_\mathrm{G}$  at $D/\epsilon_0 = -0.3\,$V/nm. The dashed lines indicate the corresponding features identified in \textbf{a}. Near the first feature (red), the neutral exciton resonance begins to blueshift. Near the second feature (blue), the $X^0$ resonance loses amplitude while the positively charged exciton $X^+$ becomes more pronounced. These changes are consistent with successive hole occupation of the two valleys. \textbf{c} Comparison of measured exciton valley splitting $|\Delta E|$ (purple) with the rescaled gate voltage separation $\Delta V_{\mathrm{VB}}$ (black) (see Supporting Information).}
    \label{fig:5}
\end{figure*}

\subsection{Displacement field enhancement of the valley splitting}
Figure~\ref{fig:4}a shows the neutral exciton resonance energy $E_0$ for $\sigma_+$ excitation as a function of $D$ and $V_\mathrm{G}$. The pronounced redshift at positive $D$, discussed in the previous section, persists over a broad range of gate voltages. At sufficiently large negative $V_\mathrm{G}$, however, the resonance blueshifts and its $D$ dependence changes considerably. This behavior is consistent with hole doping of WSe\textsubscript{2}, where the reduction of the exciton binding energy due to screening can outweigh band gap renormalization~\cite{Chernikov2015}. In this regime, the onset of the redshift shifts towards larger positive $D$ values. The corresponding data for $\sigma_-$ excitation exhibit qualitatively similar behavior (see Supporting Information).

To determine how these changes affect the valley splitting, we determine the $X^0$ resonance energies for both helicities and calculate $|\Delta E|$, as shown in Fig.~\ref{fig:4}b. The resulting map reveals a pronounced asymmetry between negative and positive $D$-fields together with a distinct gate-voltage dependence. While the valley splitting is substantially enhanced for positive $D$ (see yellowish color in Fig.~\ref{fig:4}b), it becomes strongly suppressed in parts of the hole-doped regime (see dark bluish color in Fig.~\ref{fig:4}b). This suppression may be related to unequal hole occupation of the two valleys of the valence band, which modifies the excitonic response through valley-dependent phase-space filling and many-body interactions. The role of the successive hole occupation of the two valleys is examined in more detail below.  The largest value of the exciton valley splitting reaches  $3.5\,$meV (dark yellow color) close to the boundary of the hole-doped regime at positive $D$.

A key question is how strongly the proximity-induced valley splitting can be controlled electrically while preserving the magnetic configuration of CrI\textsubscript{3}. Fig.~\ref{fig:4}c addresses this question by comparing the $D$-field dependence of $|\Delta E|$ at three representative gate voltages. At $V_\mathrm{G}=0\,$V and $V_\mathrm{G}=1.6\,$V, the splitting increases from approximately $2$ to $3\,$meV as $D/\epsilon_0$ increases from 0 to about $0.5\,$V/nm, corresponding to an enhancement of $50\,\%$. The similar behavior of both traces demonstrates that this pronounced electrical tunability is robust over a large range of gate voltages. At larger $D$-fields, the splitting reaches a maximum and subsequently decreases slightly. A qualitatively different behavior is observed at $V_\mathrm{G}=-2.6\,$V. In this hole-doped regime, $\Delta E$ is strongly suppressed at negative $D$ but increases to approximately $2\,$meV at large positive $D$. The observed enhancement is consistent with theoretical predictions that an out-of-plane electric field can modify the relative band alignment and thereby tune the proximity-induced valley splitting through spin-selective interlayer hybridization~\cite{zollner2023strong,xie2018electric}. The behavior is consistent with the spin-selective interlayer hybridization discussed in Fig.~\ref{fig:3}, in which enhanced VB hybridization increases the valley splitting while CB contributions may limit its growth at larger displacement fields. 

\subsection{Valley-selective hole filling and valence-band splitting}
To further examine the role of VB hybridization, we investigate the successive onset of hole occupation in the two valley-resolved WSe\textsubscript{2} valence bands. The gate-voltage separation between the corresponding filling thresholds provides a qualitative measure of their energy separation. We track these thresholds using the gate-voltage dependence of the MCD, which is sensitive to differences in the spin-sensitive optical properties of the two valleys. As the Fermi level is lowered by applying negative gate voltages, the two valence bands are expected to become populated successively due to their proximity-induced energy splitting. Hole doping modifies the excitonic response through phase-space filling and the formation of exciton polarons, leading to changes in the exciton resonance energies and amplitudes ~\cite{SchmittRink1985Theory,Wang2017,Efimkin2017,Back2017}. The successive occupation of the two VB valleys should therefore produce distinct features in the gate-voltage dependence of the MCD. To identify these features, we extract the amplitude of the $X^0$ resonance in the MCD spectra and plot the derivative of its amplitude with respect to $V_\mathrm{G}$ in Fig.\ref{fig:5}a (details in Supporting Information). It reveals two distinct features, highlighted by the red and blue dashed lines, which we associate with the successive onset of hole occupation in upper and lower valley-resolved WSe\textsubscript{2} valence bands, respectively. At negative $D$, the gate voltage separation between the two hole-filling thresholds remains approximately constant. At positive $D$, however, the lower band (blue) bends towards more negative $V_\mathrm{G}$ while the upper band continues with a similar $D$ dependence. Consequently, their gate-voltage separation $\Delta V_{\mathrm{VB}}$ increases substantially. This behavior is consistent with an increasing energy separation between the two valence bands. As the upper band is shifted to higher energies by enhanced hybridization, a larger gate-voltage change is required to lower the Fermi level into the second band. The kink in the lower band defines the onset of the $D$-induced increase of the valence band splitting. 

The assignment of the two features to the hole filling of the spin-split valence bands is further supported by the RC spectra in Fig.~\ref{fig:5}b, measured at $D/\epsilon_0 = -0.3\,$V/nm under $\sigma_+$ excitation. The dashed lines mark the corresponding gate voltages extracted from the MCD data in Fig.~\ref{fig:5}a. At the red dashed line, the $X^0$ resonance begins to blueshift due to the onset of hole doping of the upper VB. At the lower valence band transition (blue), the $X^0$ resonance loses amplitude while the lower-energy resonance of the $X^+$ excitons becomes more pronounced. This behavior is consistent with the occupation of the opposite valley, providing additional holes that can participate in the formation of positively charged excitonic states. The correspondence between these spectral changes and the MCD features supports their identification with the successive hole occupation of the two valence bands. 
Additional support for this assignment is provided by the gate-voltage dependence of the fitted neutral exciton resonance energy and amplitude shown in the Supporting Information. The onset of the resonance energy shift follows the first hole-filling threshold (red), whereas the reduction in resonance amplitude coincides with the second threshold.

To examine how the observed hole-filling behavior relates to the $D$-field-induced enhancement of the exciton valley splitting, we determine the gate-voltage separation $\Delta V_{\mathrm{VB}}$ between the spin-split valence bands from the MCD map (see black arrow in Fig.~\ref{fig:5}a). Figure~\ref{fig:5}c compares its $D$-field dependence with the measured exciton valley splitting $\Delta E$. For this qualitative comparison, $\Delta V_{\mathrm{VB}}$ is mapped onto an energy scale using a linear transformation. Both quantities exhibit a similar displacement-field dependence up to $D/\epsilon_0 \approx 0.4\,$V/nm, where both valence band filling thresholds can still be reliably extracted. As the conversion parameters are not independently calibrated, this comparison does not provide a quantitative determination of the VB splitting or its contribution to the exciton splitting. Nevertheless, the increasing separation of the valley-dependent hole filling provides complementary evidence that an enhanced VB splitting contributes to the displacement-field-induced increase of $\Delta E$, consistent with the spin-selective VB hybridization inferred from exciton energy shifts in Fig.\ref{fig:3}.  Both the $D$-field-induced enhancement of the valley splitting and the valley-independent exciton energy shift are reproduced in a second sample (see Supporting Information, Fig.~S7). 

\section{Conclusion}
In conclusion, our experiments establish electric displacement fields as a means of tailoring magnetic proximity effects in WSe\textsubscript{2}/trilayer CrI\textsubscript{3} heterostructures. The electrically induced increase in the exciton valley splitting from $2$ to $3\,$meV together with the analysis of valley-selective hole filling highlights the importance of the respective valence-band alignment in determining the magnitude of the proximity-induced valley splitting. At larger displacement fields, the increasing contribution of conduction-band hybridization, inferred from the evolution of the charge-transfer exciton resonance, may limit further enhancement of the splitting.

Beyond the electrically controlled lifting of the valley degeneracy, we identify a distinct magnetic response that is independent of the valleys. The reversal of the magnetization of the middle layer of CrI\textsubscript{3} shifts the exciton energies in both valleys by the same amount, reaching $1.6\,$meV, although the  magnetization of the interfacial layer remains unchanged. The distinct electric-field responses of the antiferromagnetic and ferromagnetic configurations suggest that the electronic states available for hybridization with WSe\textsubscript{2} depend on the magnetic order within the CrI\textsubscript{3} trilayer. The electronic properties of such heterostructures can thus be tailored not only through the relative alignment of the constituent bands but also by modifying the electronic structure of the magnetic proximity partner itself.

Theoretical studies predict that valley splittings exceeding 10 meV might be achieved in WSe\textsubscript{2}/CrI\textsubscript{3} heterostructures by combining twist-angle engineering and electric fields~\cite{zollner2023strong}. Extending these approaches to include control over internal magnetic order opens further perspectives for designing magnetic van der Waals heterostructures with tailored spin, valley, and optical properties.

\section{Methods}
The flakes were obtained by heat-assisted mechanical exfoliation of bulk crystals onto Si/SiO\textsubscript{2} substrates. To protect the air-sensitive materials, WSe\textsubscript{2} and CrI\textsubscript{3} were exfoliated in a nitrogen-filled glovebox, whereas graphite and hexagonal boron nitride (hBN) were prepared under ambient conditions before being introduced into the glovebox. Flakes suitable for device fabrication were selected with the aid of an automated flake-identification algorithm~\cite{Uslu2024,Uslu2025Dec}. The heterostructure was assembled inside the glovebox using a SiN--Au cantilever-assisted dry transfer technique~\cite{wang2023clean}. Atomic force microscopy was used to assess the hBN thickness and to determine the required voltages applied to the top and bottom gates according to
\[
V_{\mathrm{G}} = \frac{V_{\mathrm{BG}} + \beta V_{\mathrm{TG}}}{1 + \beta}, \qquad
D = \frac{\epsilon_0\epsilon_\mathrm{hBN}}{2} \left( \frac{V_{\mathrm{TG}}}{d_\mathrm{TG}} - \frac{V_{\mathrm{BG}}}{d_\mathrm{BG}} \right), 
\]
where \( V_{\mathrm{BG}} \) and \( V_{\mathrm{TG}} \) are the voltages applied to the bottom and top gates, respectively; \( \beta = d_{\mathrm{BG}} / d_{\mathrm{TG}} \) is the ratio of the bottom and top gate dielectric thicknesses determined by atomic force microscopy, and $\epsilon_0$ and $\epsilon_\mathrm{hBN}=3.4$ are the vacuum permittivity and the relative permittivity of hBN, respectively. The quantity $D/\epsilon_0$ is used throughout to express the nominal out-of-plane electric displacement field in units of V/nm.

Reflection contrast measurements were performed in a liquid-helium-cooled attocube setup at $4.2\,$K. A white-light source was used to illuminate the sample, and the helicity of the light was controlled using a variable phase retarder~\cite{Tebbe2023Dec}. The reflected light was coupled into an optical fiber and guided to a spectrometer. From this the RC is calculated as $\mathrm{RC} = \frac{I(E)-I_{\mathrm{BG}}(E)}{I_{\mathrm{ref}(E)} - I_{\mathrm{BG}}(E)}$, where $I(E)$ is the reflected intensity measured on the heterostructure, $I_{\mathrm{BG}}$ is the background spectrum taken without illumination and $I_{\mathrm{ref}}$ is the reflected intensity measured at a reference position without WSe\textsubscript{2}. The MCD is calculated as $\mathrm{MCD} = \frac{I_+(E) - I_-(E)}{I_+(E) + I_-(E)}$, where $I_\pm(E)$ is the spectrum recorded with $\sigma_\pm$ polarized light. To track the magnetic switching of the CrI\textsubscript{3}, the MCD signal in Fig.~\ref{fig:2}c was obtained by averaging the spectra over the energy range from $1.74\,$eV to $1.795\,$eV. Details of the  MCD fitting used in Fig.~\ref{fig:5}a are provided in the Supporting Information.

\section{Data availability}
The data supporting the findings are available in a Zenodo repository under accession code https://doi.org/10.5281/zenodo.25315893. 

\section{Supporting Information}

Optical micrographs of the investigated heterostructures; additional displacement-field- and gate-voltage-dependent reflection-contrast spectra; details of reflection-contrast and magnetic circular dichroism fitting procedures; gate-voltage dependence of the switching-induced exciton energy shift; comparison of antiferromagnetic and ferromagnetic CrI$_3$ configurations; additional exciton-energy maps and optical signatures of valley-selective hole filling; reproducibility measurements on a second device.
  
\section{Acknowledgements} 
This work was supported by the Deutsche Forschungsgemeinschaft (DFG, German Research Foundation) - 576172609 and by the Deutsche Forschungsgemeinschaft (DFG, German Research Foundation) under Germany's Excellence Strategy – Cluster of Excellence Matter and Light for Quantum Computing (ML4Q) EXC 2004/2 – 390534769. R.G. acknowledges support of ERC Consolidator grant QTWIST (no. 101001515), European Quantum Flagship Project 2DSIPC (no. 820378) and EPSRC (grant numbers EP/V007033/1, EP/V026496/1 and EP/Z531121/1). K.W. and T.T. acknowledge support from the CREST (JPMJCR24A5), JST and World Premier International Research Center Initiative (WPI), MEXT, Japan.

\section{References}

\end{document}


\title{Supporting Information:\\ Electric and magnetic control of proximity coupling in WSe\textsubscript{2}/CrI\textsubscript{3} heterostructures}
\author{Felix Hellenkamp}
\author{Yiheng Li}
\author{Lutz Waldecker}
\affiliation{2nd Institute of Physics and JARA-FIT, RWTH Aachen University, 52074 Aachen, Germany}
\author{Wendong Wang}
\affiliation{National Graphene Institute, University of Manchester, Manchester M13 9PL, United Kingdom}
\affiliation{Department of Physics and Astronomy, University of Manchester, Manchester M13 9PL, United Kingdom}
\author{Natalie Kuhn}
\affiliation{2nd Institute of Physics and JARA-FIT, RWTH Aachen University, 52074 Aachen, Germany}
\author{Kenji Watanabe}
\affiliation{Research Center for Electronic and Optical Materials, National Institute for Materials Science, 1-1 Namiki, Tsukuba 305-0044, Japan}
\author{Takashi Taniguchi}
\affiliation{Research Center for Materials Nanoarchitectonics, National Institute for Materials Science, 1-1 Namiki, Tsukuba 305-0044, Japan}
\author{Roman Gorbachev}
\affiliation{National Graphene Institute, University of Manchester, Manchester M13 9PL, United Kingdom}
\affiliation{Department of Physics and Astronomy, University of Manchester, Manchester M13 9PL, United Kingdom}
\author{Christoph Stampfer}
\affiliation{2nd Institute of Physics and JARA-FIT, RWTH Aachen University, 52074 Aachen, Germany}
\affiliation{Peter Gr\"unberg Institute (PGI-9), Forschungszentrum J\"ulich, 52425 J\"ulich, Germany}
\author{Bernd Beschoten}
\email{bernd.beschoten@physik.rwth-aachen.de}
\affiliation{2nd Institute of Physics and JARA-FIT, RWTH Aachen University, 52074 Aachen, Germany}

\linespread{1}
\maketitle
\newpage 
\tableofcontents
\newpage

\section{Optical micrographs of the investigated devices}

\begin{figure*}[h]
    \centering
    \includegraphics[width = \textwidth]{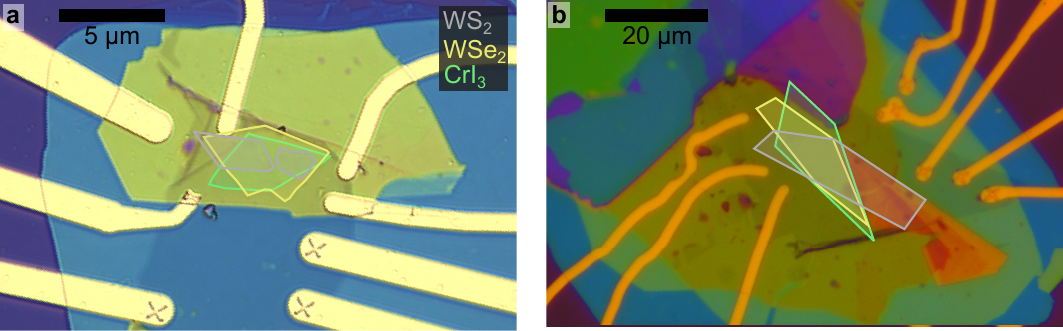}
    \caption{Microscope images of \textbf{a} sample 1  and \textbf{b} sample 2. The outlines indicate the positions of the WSe\textsubscript{2}, CrI\textsubscript{3}, and WS\textsubscript{2} flakes. All experimental data presented in the main text were obtained from sample 1, while measurements on sample 2 were performed to examine the reproducibility of the main findings. The optical measurements were carried out in the respective WSe\textsubscript{2}/CrI\textsubscript{3} overlap region of each sample.}
    \label{fig:Sample}
\end{figure*}
\newpage

\section{Displacement-field and gate-voltage dependence of the RC spectra}
\begin{figure*}[h]
    \centering
    \includegraphics[width=1\linewidth]{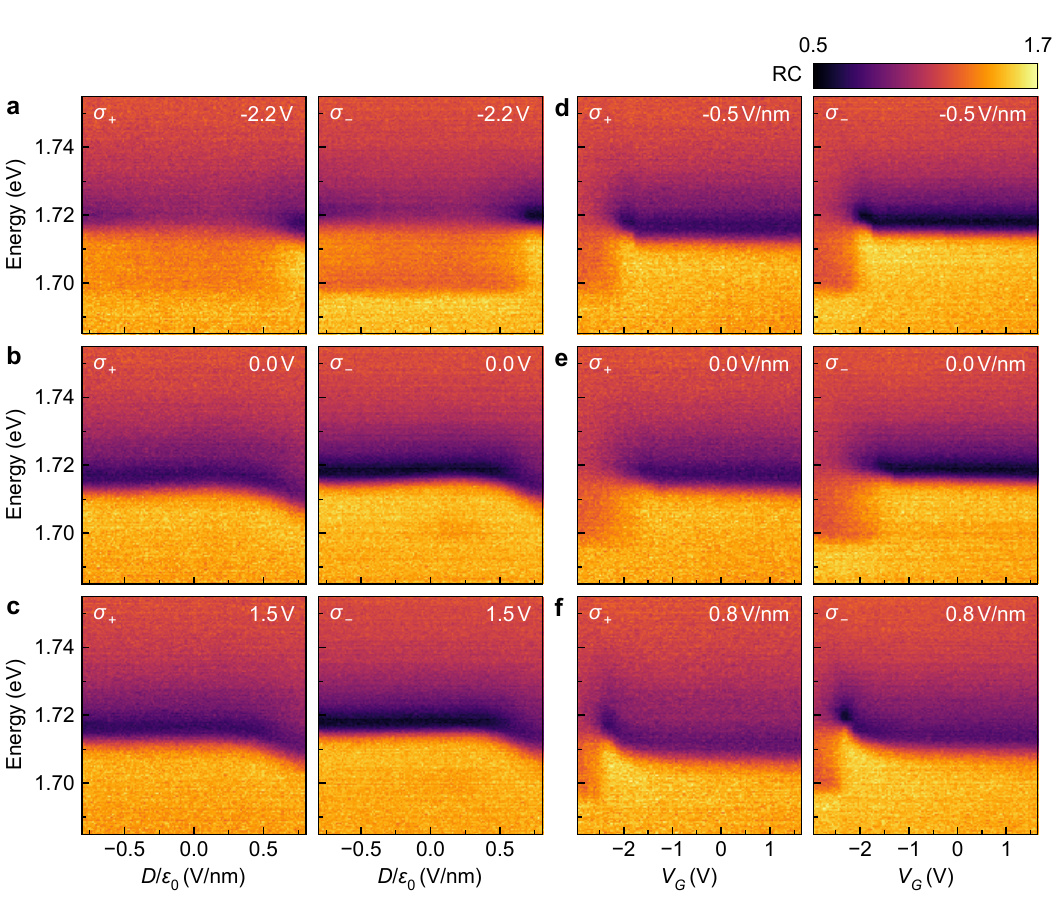}
    \caption{\textbf{a-c} RC spectra as a function of $D$ field for fixed effective gate voltage of $V_\mathrm{G}=-2.2$, $0$ and $1.5\,$V, respectively. \textbf{d-f} RC spectra as a function of $V_\mathrm{G}$ for fixed displacement field $D/\epsilon_0 = -0.5$, 0 and 0.8~V/nm, respectively. For each panel, the spectra recorded under $\sigma_+$ and $\sigma_-$ excitation are shown side by side.}
    \label{fig:RawSpec}
\end{figure*}
\newpage

\section{Fitting of RC spectra}
Each RC spectrum was fitted with three Fano resonances, for the positively charged ($X^+$), neutral ($X^0$) and charge-transfer ($X^\mathrm{CT}$) excitons, and a constant offset $B$:
\begin{equation*}
    RC(E) = \sum_{k\,\in\,\{+,\,0,\,\mathrm{CT}\}} \frac{A^k}{1+F^2}\,
    \frac{\left(F\gamma^k + E - E_0^k\right)^2}{\left(E-E_0^k\right)^2 + \left(\gamma^k\right)^2} + B ,
\end{equation*}
with amplitude $A^k$, width $\gamma^k$ and resonance energy $E_0^k$. The asymmetry factor $F$ is shared by the three resonances of a spectrum. Spectra for $\sigma_+$ and $\sigma_-$ excitation were fitted independently over the photon-energy range $1.66$--$1.77\,$eV.

The parameters minimize
\begin{equation*}
    C = \frac{1}{2}\sum_i \left[RC_i - RC(E_i)\right]^2
    + 6\left(E_0^0 - E_0^+ - 0.012\right)^2
    + 2\left(\gamma^+ - 0.0045\right)^2 ,
\end{equation*}
where $RC_i$ is the measured reflection contrast at photon energy $E_i$ and energies are in eV. The two penalty terms favor a $12\,$meV splitting between $X^0$ and $X^+$ and an $X^+$ width of $4.5\,$meV. In addition, $E_0^+ \leq E_0^0 - 7\,$meV and $E_0^0 \leq E_0^\mathrm{CT}$ were imposed as hard constraints, and all parameters were restricted to the intervals in Tab.~\ref{tab:bounds}. The bounds on $X^\mathrm{CT}$ ($E_0^\mathrm{CT} \geq 1.721\,$eV, $\gamma^\mathrm{CT} \geq 3\,$meV, $A^\mathrm{CT} \leq 0.15$) prevent this weak resonance, which overlaps with $X^0$, from fitting noise or absorbing part of the $X^0$ line.

\begin{table}[h]
    \centering
    \begin{tabular}{c|c|c}
        Parameter & Lower bound & Upper bound \\
        \hline
        $E_0^+\,$(eV)             & $1.68$  & $1.71$  \\
        $\gamma^+\,$(meV)         & $0.3$   & $20$    \\
        $A^+$                     & $0$     & $\infty$ \\
        $E_0^0\,$(eV)             & $1.698$ & $1.725$ \\
        $\gamma^0\,$(meV)         & $0.3$   & $\infty$ \\
        $A^0$                     & $0$     & $\infty$ \\
        $E_0^\mathrm{CT}\,$(eV)   & $1.721$ & $1.74$  \\
        $\gamma^\mathrm{CT}\,$(meV) & $3$   & $12$    \\
        $A^\mathrm{CT}$           & $0$     & $0.15$  \\
        $F$                       & $-\infty$ & $\infty$ \\
        $B$                       & $0$     & $\infty$ \\
    \end{tabular}
    \caption{Parameter bounds used in the fits of the RC spectra.}
    \label{tab:bounds}
\end{table}
\newpage

\section{Gate-voltage dependence of the switching-induced exciton energy shift}
\begin{figure*}[h]
    \centering
    \includegraphics[width=0.5\linewidth]{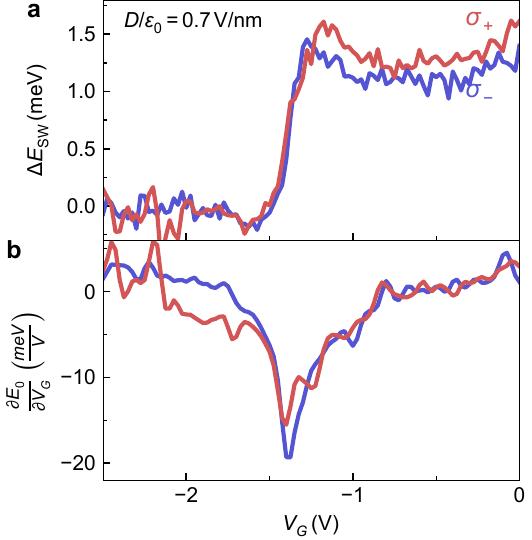}
    \caption{\textbf{a}~Switching-induced exciton energy shift $\Delta E_\mathrm{SW}$ as a function of effective gate voltage $V_\mathrm{G}$ at $D/\epsilon_0=0.7\,$V/nm for both light helicities. $\Delta E_\mathrm{SW}$ is strongly suppressed as $V_\mathrm{G}$ decreases below $V_\mathrm{G} = -1.3\,$V. \textbf{b}~Corresponding derivative of the exciton resonance energy with respect to gate voltage ($\partial E_0/\partial V_\mathrm{G}$), exhibiting a pronounced minimum around $V_\mathrm{G} = -1.3\,$V. The suppression of $\Delta E_\mathrm{SW}$ coincides with the onset of hole doping in WSe\textsubscript{2}, suggesting that the switching-induced energy shift depends strongly on the carrier occupation of WSe\textsubscript{2}. This correlation between the switching-induced energy shift and the variation of the exciton resonance energy resembles the behavior observed as a function of displacement field in Figs.~3c and 3f of the main text. The microscopic origin of this correlation remains unresolved.}
    \label{fig:Switch_size_dE_VG}
\end{figure*}
\newpage

\section{Hybridization signature for antiferromagnetic and ferromagnetic CrI\textsubscript{3} alignment}
\begin{figure}[h]
    \centering
    \includegraphics[width=0.5\linewidth]{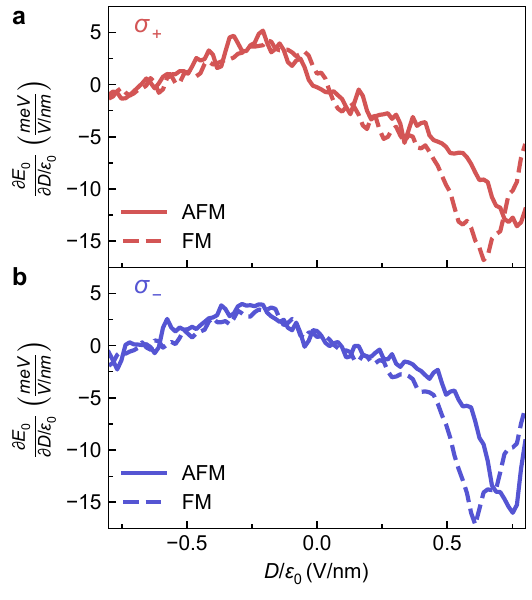}
    \caption{Displacement-field dependence of the neutral-exciton energy derivatices for antiferromagnetic and ferromagnetic CrI\textsubscript{3} alignment.
    $\partial E_0/\partial(D/\varepsilon_0)$ as a function of $D/\varepsilon_0$ for (\textbf{a}) $\sigma^+$ and (\textbf{b}) $\sigma^-$ (blue) excitation at $V_\mathrm{G} = 0$\,V. Solid and dashed lines corresponds to the layered antiferromagnetic (AFM) configuration at $B = 1.6$\,T and the fully ferromagnetic (FM) configuration at $B = 1.8$\,T, respectively. The two configurations differ only in the magnetization of the middle CrI\textsubscript{3} layer.
    For both helicities, the derivative becomes strongly negative at positive $D$, consistent with enhanced VB hybridization discussed in the main text (Fig.~3c). For FM alignment, this decrease sets in at a smaller displacement field ($D/\varepsilon_0 \approx 0.35$\,V/nm) than for AFM alignment ($\approx 0.5$\,V/nm). The minimum of the derivative shifts in the same way. The partial recovery beyond the minimum is consistent with an increasing CB contribution counteraction the VB-induced redshift. The minimum lies at $\approx 0.6$--$0.65$\,V/nm for FM and at $\approx 0.75$\,V/nm for AFM alignment.
    Since $\Delta E_\mathrm{SW} = E_{0,\mathrm{AFM}} - E_{0,\mathrm{FM}}$, this offset is also consistent with the $D$ dependence of the switching-induced shift in Fig.~3f. $\Delta E_\mathrm{SW}$ grows while the FM derivative is more negative and decreases above $\approx 0.7$\,V/nm, where the two curves cross.
       }
    \label{fig:dEdD_AFM_FM}
\end{figure}
\newpage

\section{Displacement-field and gate-voltage dependence of the exciton resonance energy $E_0$ under $\sigma_-$ excitation}
\begin{figure}[h]
    \centering
    \includegraphics[width=0.5\linewidth]{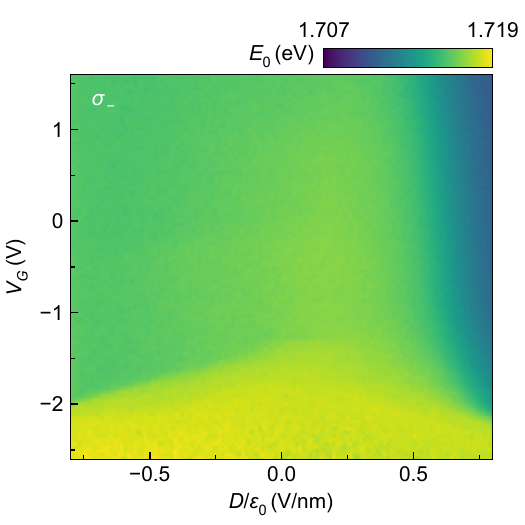}
    \caption{The fitted resonance energy $E_0$ exhibits qualitatively the same behavior as observed for $\sigma_+$ excitation in Fig.~4a of the main text. While the resonance energy remains largely unchanged at negative displacement fields over a broad range of gate voltages, a pronounced redshift develops at positive $D$. In the hole-doped regime at negative $V_\mathrm{G}$, the resonance blueshifts and the onset of the displacement-field-induced redshift shifts towards larger positive $D$.}
    \label{fig:E0_sigma_minus}
\end{figure}
\newpage

\section{Fitting of MCD spectra}
To extract the derivative of the $X^0$ MCD spectrum with respect to the gate voltage a sum of two dispersive Lorentzians and a constant offset was fitted to each spectrum:
\begin{equation*}
    \mathrm{MCD}(E) = A^+\frac{E - E_0^+}{(E - E_0^+)^2 + (\gamma^+)^2}
    + A^0\frac{E - E_0^0}{(E - E_0^0)^2 + (\gamma^0)^2} + B.
\end{equation*}
The superscripts $+$ and $0$ denote the positively charged and neutral exciton resonances, respectively. For each resonance, $A$ is the amplitude, $\gamma$ the width, and $E_0$ the resonance energy. $E$ is the photon energy and $B$ is a constant offset. No separate $X^\mathrm{CT}$ term was included since the resonance does not show up in the MCD.

Each spectrum was fitted independently from the same initial values, without smoothing. The parameters were restricted to the intervals listed in Tab.~\ref{tab:bounds_mcd}. In contrast to the RC fits, no additional cost-function penalties or inequality constraints were applied.

\begin{table}[h]
    \centering
    \begin{tabular}{c|c|c}
        Parameter & Lower bound & Upper bound \\
        \hline
        $E_0^+\,$(eV) & $1.69$ & $1.70$ \\
        $\gamma^+\,$(meV) & $0.2$ & $\infty$ \\
        $A^+\,$(eV) & $0$ & $\infty$ \\
        $E_0^0\,$(eV) & $1.705$ & $1.725$ \\
        $\gamma^0\,$(meV) & $0$ & $\infty$ \\
        $A^0\,$(eV) & $0$ & $0.01$ \\
        $B$ & $-\infty$ & $\infty$ \\
    \end{tabular}
    \caption{Bounds used for each parameter when fitting the MCD spectra.}
    \label{tab:bounds_mcd}
\end{table}

To obtain $\frac{\partial A^0_\mathrm{MCD}}{\partial V_\mathrm{G}}$ displayed in Fig.~5a, $A^0$ was smoothed along $D$ and $V_\mathrm{G}$ by a Gaussian filter, and the derivative with respect to $V_\mathrm{G}$ was calculated.
For the comparison in Fig.~5c of the main text, the gate-voltage separation $\Delta V_\mathrm{VB}$ between the two hole-filling thresholds extracted from Fig.~5a was rescaled by the linear transformation $\Delta E_\mathrm{scaled}=a\Delta V_\mathrm{VB}+b$, with $a=0.98\,$meV/V and $b=1.74\,$meV. These parameters provide a scaling and offset for comparing the $D$-field dependence of $\Delta V_\mathrm{VB}$ with the measured exciton valley splitting $|\Delta E|$. They do not give a quantitative conversion of the gate-voltage separation into a valence-ban energy splitting.
\newpage

\section{Optical signatures of valley-selective hole filling}
\begin{figure}[h]
    \centering
    \includegraphics[width=1\linewidth]{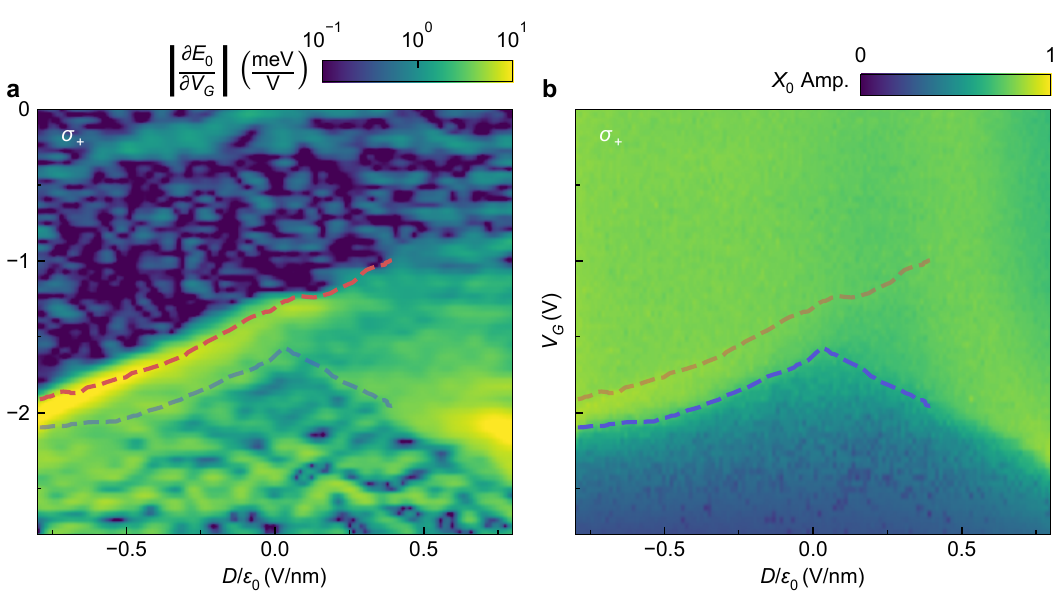}
    \caption{\textbf{a}~Magnitude of the gate-voltage derivative of the neutral exciton resonance energy $|\partial E_0/\partial V_\mathrm{G}|$ as a function of $D$ and $V_\mathrm{G}$ for $\sigma_+$ excitation. The pronounced change in the derivative follows the red dashed line extracted from the MCD data in Fig.~5a of the main text, consistent with the onset of hole occupation in the upper WSe\textsubscript{2} valence band. The resulting carrier-induced screening modifies the exciton binding energy and hence the resonance energy.  \textbf{b}~Neutral exciton amplitude as a function of $D$ and $V_\mathrm{G}$ for $\sigma_+$ excitation. The reduction in amplitude approximately follows the blue dashed line extracted from the MCD data, which is associated with the onset of hole occupation in the lower (K$'$ valley) valence band. The occupation of this band favors the formation of positively charged excitons involving resident holes in the valley opposite to that of the optically excited electron-hole pair. The correspondence between the changes in the neutral-exciton resonance energy and amplitude and the two features identified in the MCD data further supports their assignment to successive hole filling of the two valley-resolved valence bands.}
    \label{fig:VB_filling}
\end{figure}
\newpage

\section{Reproducibility of the main results in a second sample}

\begin{figure}[h]
    \centering
    \includegraphics[width=1\linewidth]{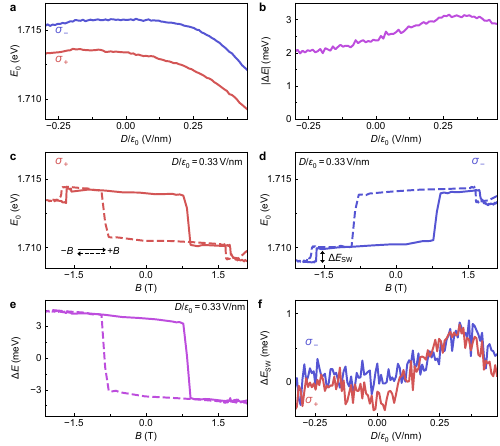}
    \caption{\textbf{Exciton response to the displacement field and magnetic configuration of trilayer CrI\textsubscript{3} of the second sample.} All measured at $V_\mathrm{G}=0V$. \textbf{a} Neutral exciton resonance energy $E_0$ as a function of $D/\epsilon_0$ for $\sigma_+$ (red) and $\sigma_-$ (blue) excitation. \textbf{b} Exciton valley splitting $|\Delta E| = |E_0^+ - E_0^-|$ as a function of $D/\epsilon_0$. The splitting increases by approximately $50\,\%$, from $2\,$meV  at $D/\epsilon_0\approx -0.25$V/nm to $3\,$meV at $D/\epsilon_0\approx 0.25$~V/nm,  over a displacement field interval comparable to that of Fig.~4c in the main text. \textbf{c,d} Neutral-exciton resonance energy $E_0$ as a function of the out-of-plane magnetic field $B$ under (\textbf{c}) $\sigma_+$ and (\textbf{d}) $\sigma_-$ excitation, measured at $D/\epsilon_0 = 0.33\,$V/nm. Solid (dashed) lines denote trace (retrace) as indicated by the arrows in panel \textbf{c}. The inner transition at $|B| \approx 0.8\,$T is associated with the reversal of the magnetization of the interfacial  CrI\textsubscript{3} layer, whereas the outer transition at $|B| \approx 1.7\,$T is associated with the reversal of the CrI\textsubscript{3} middle layer, analogous to Figs.~2a,2b of the main text. \textbf{e} Magnetic-field-dependent exciton valley splitting $\Delta E = E_0^{+} - E_0^{-}$ at $0.33\,$V/nm. The inner transition reverses the sign of the valley splitting, while the helicity-independent energy shift at the outer transition cancels in $\Delta E$. \textbf{f} Size of the switching-induced exciton energy shift $\Delta E_\mathrm{SW}$ resulting from (\textbf{c}) and (\textbf{d}), associated with magnetization reversal of the middle CrI\textsubscript{3} layer, as a function of $D/\epsilon_0$ for both helicities. }
    \label{fig:paul_3x2}
\end{figure}

To demonstrate the reproducibility of our main findings, we investigated a second dual-gated monolayer WSe\textsubscript{2}/trilayer CrI\textsubscript{3} heterostructure. As in the first sample, we observe a displacement-field-induced enhancement of the exciton valley splitting by approximately $50\%$ and a valley-independent exciton energy shift associated with reversal of the middle CrI\textsubscript{3} layer. The latter also exhibits a characteristic nonmonotonic displacement-field dependence. Interestingly, both effects develop at smaller displacement fields in the second sample. This correlated behavior is consistent with their common origin in interlayer hybridization. Quantitative differences between the two samples may arise from variations in the twist angle, relative band alignment, and interlayer coupling.

\newpage